\documentclass[aps,prl,twocolumn,showpacs,superscriptaddress,longbibliography]{revtex4-2}
\usepackage[T1]{fontenc}

\usepackage{graphicx}
\usepackage{color}
\usepackage{amsfonts}

\usepackage{isomath}
\usepackage{amsmath}
\usepackage{amsthm}
\usepackage{amsfonts}
\usepackage{amssymb}
\usepackage{fdsymbol}
\usepackage{braket}
\usepackage{gensymb}

\let\oldAA\AA
\renewcommand{\AA}{\text{\normalfont\oldAA}}

\begin{document}

\title{Stacking- and twist-tunable electronic structure of transition metal dichalcogenide semiconductors}
\author{Thomas S.  Nielsen}
\affiliation{Department of Physics and Astronomy, Aarhus University, 8000 Aarhus C, Denmark}
\author{Chakradhar Sahoo}
\affiliation{Department of Physics and Astronomy, Aarhus University, 8000 Aarhus C, Denmark}
\author{Zhihao Jiang}
\affiliation{Department of Physics and Astronomy, Aarhus University, 8000 Aarhus C, Denmark}
\author{Kenji~Watanabe}
\affiliation{Research Center for Electronic and Optical Materials, National Institute for Materials Science, 1-1 Namiki, Tsukuba 305-0044, Japan}
\author{Takashi~Taniguchi}
\affiliation{Research Center for Materials Nanoarchitectonics, National Institute for Materials Science,  1-1 Namiki, Tsukuba 305-0044, Japan}
\author{Alfred J. H. Jones}
\affiliation{Department of Physics and Astronomy, Aarhus University, 8000 Aarhus C, Denmark}
\author{Søren Ulstrup}
\email{ulstrup@phys.au.dk}
\affiliation{Department of Physics and Astronomy, Aarhus University, 8000 Aarhus C, Denmark}
\date{\today}

\begin{abstract}
Moiré superlattices formed by transition metal dichalcogenide (TMD) bilayers are promising systems for simulating many-body models. Angle-resolved photoemission spectroscopy (ARPES) directly measures the underlying excitation spectrum, however, accessing moiré bands in TMDs with ARPES is challenging due to the small energy scales of the interactions. Here, we present ARPES measurements of TMD hetero- and homo-bilayers assembled via the dry-transfer technique and using polymer gel-assisted exfoliation to obtain single-layer flakes with high yield. We quantify interlayer hybridization strengths from the $\mathrm{\Gamma}$-valley bands as well as variations in intrinisic linewidths from 0.16 to 0.33 eV. Our results provide an overview of ARPES band parameters across TMD bilayers with different stacking and twist angle configurations, enabling further optimization and selection of heterostructures for accessing moiré physics of TMD superlattices. 
\end{abstract}

\maketitle

\section{Introduction}

The two-dimensional (2D) transition metal dichalcogenides (TMDs) with composition MX$_2$ where M$=\{$Mo,W$\}$ and X$=\{$Se,S$\}$ are direct gap semiconductors that exhibit strong Coulomb interactions in the limit of single layers \cite{mak2010atomically,Wang:2012,Qiu:2013,Ugeda2014,zhangdirect2014,zhang2016electronic,Katoch:2018}. In twisted bilayer stackings combining these materials, the presence of flat bands with tunable electron filling lead to correlated phases such as correlated insulators, generalized Wigner crystals and Mott-Hubbard bands when the Coulomb repulsion between
electrons in the superlattice becomes the dominating interaction over the kinetic energy from lattice site hopping \cite{Wu2018,Tang2020,Xu2020,Regan2020,Wang2020,Huang2021,Li2021,Li2024}. For twisted TMD bilayers, the range of twist angles where such correlated phases can be accessed is less limiting than for bilayer graphene, as evidenced by the observation of superconductivity for a variety of twist angles \cite{Andrei:2020,Xia2025,Guo:2025,Guo:2026,Xia:2026}. Van der Waals (vdW) structures containing TMDs are thus promising model systems where the properties of correlated phases can be studied through variation of materials, twist angles, and external perturbations such as electrostatic doping \cite{Xiao2020,Kennes2021}.

Angle-resolved photoemission spectroscopy (ARPES) gives access to the photohole spectral function of solids and is therefore an indispensable tool to access many-body effects in quantum materials, as well as single-particle band structure effects such as hybridization between states with different orbital, layer and lattice compositions \cite{Damascelli:2003,Sobota:2021}. The standard mechanical exfoliation techniques for producing single-layer (SL) TMD flakes used as building blocks in vdW structures limit sample sizes to the order of tens of micrometres. Additional inhomogeneities in heterostructures are often present on the micron- to sub-micron length scales, for example in the form of chemical residues stemming from the exfoliation and transfer techniques, trapped impurities and bubbles as well as strain, which impede the moiré potentials \cite{lauReproducibilityFabricationPhysics2022,palinkasCompositionStructureUbiquitous2022,purdieCleaningInterfacesLayered2018,rosenbergerNanoSqueegeeCreationClean2018}. Spatially-resolving ARPES techniques with micro- or nano-scale spatial resolution (microARPES and nanoARPES) are therefore required to gain access to the electronic structure of TMD heterostructures.

A number of microARPES and nanoARPES experiments have been performed on TMD hetero- and homo-bilayers, which extract band offsets, effective masses, band gaps and interlayer hybridization strengths \cite{Yeh:2016,Wilson:2017,Stansbury:2021,Xie:2022,Jones:2022,Ding:2022,parasharPhotoemissionStudyTwisted2023,Khalil:2023,Gatti:2023,Graham:2024b,Graham:2024,Feraco:2024,Vu:2025,gatti2026moirevalencebandreplicas}. The clearest signatures of miniband formation and appearance of moiré flat bands that underpin the strongly correlated phenomena observed in transport experiments have been reported for twisted homobilayers of WSe$_2$ \cite{Ding:2022,Gatti:2023}. In these studies, the achieved samples were of sufficiently high quality to obtain narrow intrinsic linewidths, thereby resulting in resolvable moiré features. However, the parameters necessary to observe such significant interlayer interactions using spatially-resolved ARPES have not been established, in particular for heterobilayer samples. Correlated phenomena such as moiré induced superconductivity, Mott insulators and Wigner crystals have therefore not been within reach of ARPES spectral function measurements. Similar challenges are also apparent in recent ARPES experiments on twisted MoTe$_2$ bilayers \cite{Deng:2025,Chen:2026,Chen:2026a}, where moiré bands give rise to fractionalized charges and Chern insulating phases \cite{Park:2023}. Further work is thus required to understand limiting factors in relation to sample quality and to find optimum sample configurations for reproducibly observing moiré physics in TMDs with ARPES.

\begin{figure*}[t!]
\begin{center}
\includegraphics[scale=1]{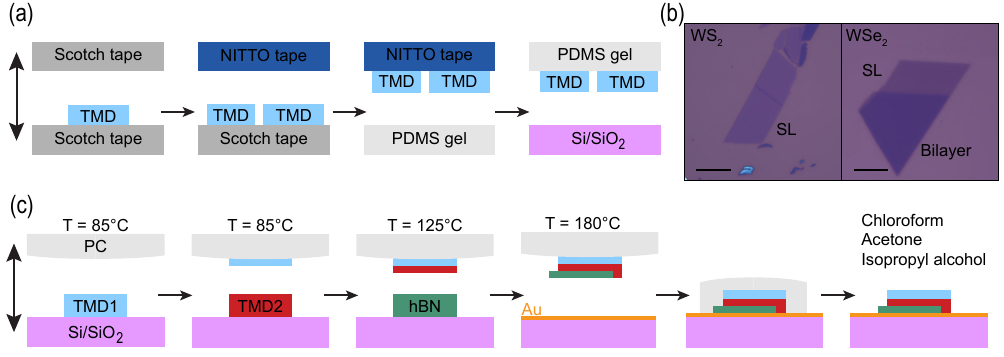}
\caption{(a) High yield gel-assisted exfoliation procedure for SL TMDs. (b) Optical images of SL WS$_2$ and WSe$_2$ flakes with long straight edges used for alignment in heterobilayers. Scale bars are 10 $\mu$m. (c) Dry-transfer stacking technique utilizing a polycarbonate (PC) stamp to fabricate TMD bilayers on hBN substrates.}
\label{Fig:1}
\end{center}
\end{figure*}

In this work we present a microARPES study of TMD heterostructures assembled via a high-yield exfoliation and dry transfer stacking procedure. We present band offsets, linewidths of electronic bands and overall spectral function characterizations of the top-most valence band states of structures with different TMD composition, stacking order and twist angle. Finally, we discuss the future prospects and limitations in relation to achieving moiré bands in ARPES measurements of TMD superlattices.

\section{Experimental Procedures}

\subsection{Mechanical exfoliation}

Mechanical exfoliation of SL TMD flakes was performed using a polydimethylsiloxane (PDMS) gel-assisted method as illustrated in Fig. \ref{Fig:1}(a). The method results in a high-yield production of flakes with dimensions on the order of 40 $\mu$m as seen via optical micrographs of WS$_2$ and WSe$_2$ flakes in Fig. \ref{Fig:1}(b) \cite{budaniaComparisonScotchTape2017,Sahoo:2025}. 

The bulk TMD crystal is initially exfoliated using scotch tape to gather a sufficient amount and density of material. A blue surface protection tape from NITTO is then pressed onto the scotch tape with exposed TMD flakes. The NITTO tape is less adhesive, allowing for further cleaving of the TMD while minimizing chemical residues \cite{liRecentProgressMechanical2022}. The NITTO tape with flakes is then gently pressed onto a PDMS gel and ripped off for a final exfoliation onto the gel. The PDMS gel then acts as a soft transfer layer which is pressed on a silicon chip with a 285 nm SiO$_2$ surface layer (SiO$_2$/Si), and carefully removed to deposit the TMD flakes. Before deposition, the SiO$_2$/Si surface is plasma cleaned in a reactive oxygen environment, leaving it in a highly oxidized activated state with a high density of dangling bonds, which increases the frequency and size of exfoliated SL flakes \cite{lukoseInfluencePlasmaTreatment2021}. At each step, the interfaces are pressed gently to ensure good contact without air bubbles between the TMD covered interfaces.

\begin{figure*}[t!]
\begin{center}
\includegraphics[scale=1]{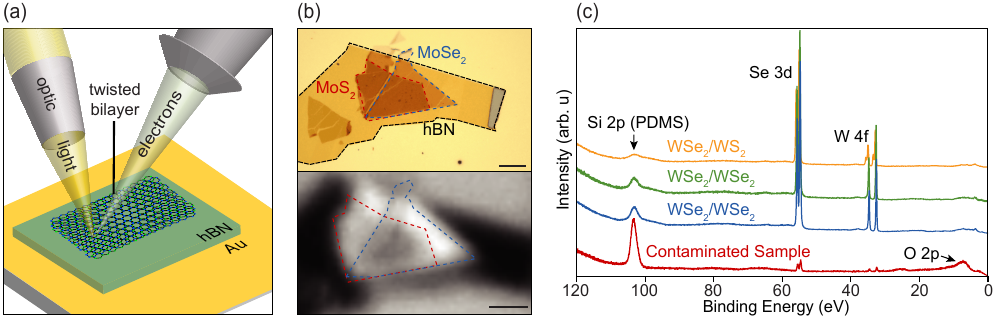}
\caption{(a) Schematic of the microARPES experiment. (b) Optical image (top) and photoemission spatial map (bottom) of an MoSe$_2$/MoS$_2$ heterobilayer sample. The spatial map is obtained by raster-scanning the sample across the focused synchrotron beam and integrating in a spectral region around the $\mathrm{\Gamma}$-valence band of the heterostructure. Scale bars are 10 $\mu$m. (c) Core level spectra for several W-based bilayer samples. For a sample contaminated by remnant polymer, the W 4f and Se 3d signal is strongly attenuated, and a strong signal around 103 eV is seen due to Si 2p state in the PDMS polymer. For other clean samples with strong core level and valence band signals, the Si 2p signal remains, and is attributed to residual PDMS from the gel-assisted exfoliation procedure. The spectrum was measured using $h\nu=145$ eV.}
\label{Fig:2}
\end{center}
\end{figure*}

\subsection{Fabrication of heterostructures}

The exfoliated SL TMD flakes are stacked into heterostructures using the dry-transfer technique with a viscoelastic polycarbonate (PC) gel as shown in Fig. \ref{Fig:1}(c). A glass slide with a PDMS protrusion is made, and a thin film of PC is placed on top using scotch tape. This PC stamp is then used to pick up the first TMD flake from the SiO$_2$/Si substrate. The PDMS and PC are both viscoelastic, and their mechanical properties can be controlled using temperature. The precise control of temperature, stamp and flake positioning is performed using an HQ Graphene Transfer System. The PC stamp is gently pressed down on the SiO$_2$/Si substrate close to the TMD flake, and heated to 85$^{\circ}$C. The temperature causes the PC stamp to soften and deform from the mechanical pressure of being pressed into the substrate. This causes the contact area of the PC to slowly increase, until it covers the TMD flake. The PC is then gently cooled to 75$^{\circ}$C, causing it to retract, now with the TMD flake attached. Then, the substrate is pulled away, and the substrate with the next flake is placed on the transfer station. The substrate with the second TMD flake is then aligned so the crystallographic edges of the flakes are parallel, and to maximize the overlap area of the single-layer parts of the flakes. If two crystallographic edges are aligned, this results in either a 0$^{\circ}$ or 60$^{\circ}$ twist angle. The second flake is then picked up with the same temperature-controlled procedure. 

The above procedure is repeated for a separate mechanically exfoliated hBN flake with a thickness in the range of 10-30 nm, which is used as atomically flat and inert support for the TMD heterostructures. The stack on the PC is then pressed onto a Au-covered SiO$_2$/Si substrate. To ensure sufficient grounding for the photoemission experiments, the TMD flakes are placed to partially extrude from the hBN to form a lateral contact to the Au. The PC is heated to 180$^{\circ}$C, above its glass transition temperature of 147$^{\circ}$C. This causes it to soften significantly, and when the stamp and substrate are separated mechanically, the PC film tears apart, leaving the sample encased in PC. Finally the PC is dissolved with chloroform, which is subsequently removed by washing the sample with acetone and isopropyl alcohol. The sample is then annealed at 250-350$^{\circ}$C in a dry H$_2$/Ar atmosphere in a tube oven for 3-5 hours, to further remove any adsorbates. Prior to microARPES measurements, the samples were finally annealed again at 250$^{\circ}$C in UHV with pressures better than 10$^{-7}$ mbar.

\subsection{Micro-focused ARPES measurements}

The microARPES experiments were performed at the AU-SGM4 beamline of the ASTRID2 light source at Aarhus University, Denmark \cite{Jones:2025}. A beam with lateral dimensions of 4 $\mu$m was achieved by placing a capillary optic 7.8 mm from the sample surface \cite{Jones:2026}. Photon energies between 20 and 145 eV were applied, with an optimum energy selected based on a photon energy scan for each sample, revealing the most favourable matrix elements for observing the dispersion around the K- and $\mathrm{\Gamma}$-valley high symmetry points of the TMDs. Photoemitted electrons were measured using a SPECS Phoibos 150 SAL analyzer with a 35 mm working distance to the sample. Energy and momentum resolutions were better than 45 meV and 0.01 Å$^{-1}$. The experimental setup is illustrated in Fig. \ref{Fig:2}(a). 

The regions of interest on the samples were determined by rastering the sample under the beam using a SmarAct piezoelectric manipulation stage. By collecting the $(x,y)$-dependent photoemission intensity a detailed map of the sample is obtained. Via comparison to an optical microscope image of the sample such a map reveals locations with TMD bilayer regions, distinguishing from SL, bare hBN and Au substrate areas, as shown in Fig. \ref{Fig:2}(b).

Characteristic valence band parameters and twist angles are extracted from the ARPES data. Binding energies of the valence band are extracted by fitting the intensity versus energy, so-called energy distribution curves (EDCs), at K and $\mathrm{\Gamma}$ using Lorentzian functions on linear backgrounds. The Au substrate is used to obtain a Fermi level reference. Hole effective masses are determined by fitting the band dispersion along the $\mathrm{\Gamma}$-K direction between $-0.1$~Å$^{-1}$ and $0.3$~Å$^{-1}$ at $\mathrm{\Gamma}$ and a $0.3$~Å$^{-1}$ momentum window centered at the valence band maximum (VBM) at K. To alleviate possible variations due to photoemission matrix elements, the analysis is repeated for three measurements performed with different photon energies. The reported errors are the weighted average of the extracted parameters across these three datasets.

For bilayers, the twist angle is determined by fitting the valence band dispersion of the K-valley of the top and bottom layer separately. Due to the surface sensitivity of ARPES, the bottom layer photoemission signal is strongly attenuated, causing increased uncertainty when determining its K-valley momentum-position. The reported twist angles therefore have errors up to $\pm1^\circ$.

\begin{figure*}[t!]
\begin{center}
\includegraphics[scale=1]{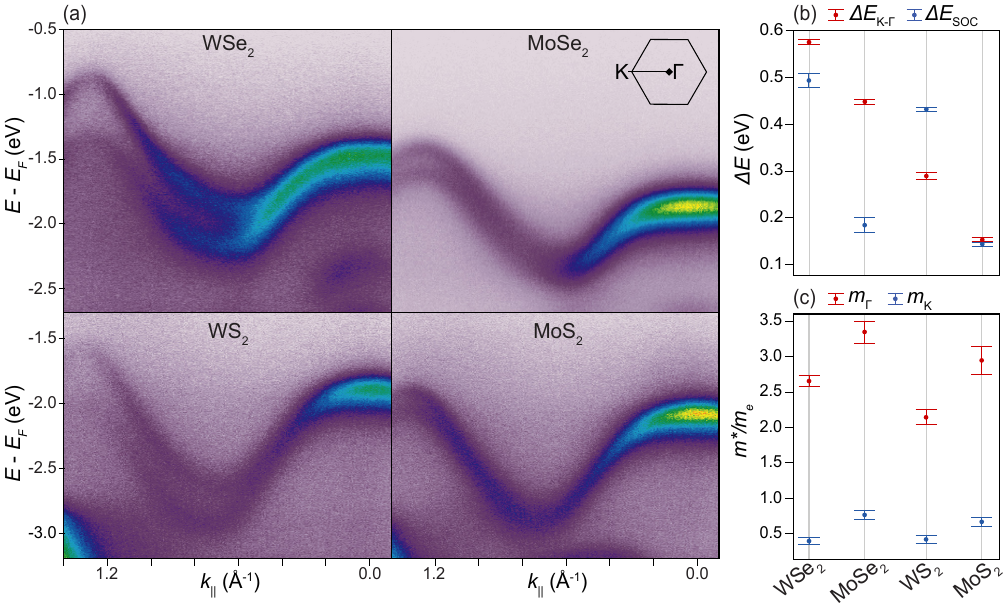}
\caption{(a) ARPES spectra for single layer TMDs. Different energy ranges are selected to display the valence bands, but the aspect ratios are maintained to allow for visual comparison of dispersions. Photon energies are $63$~eV for WSe$_2$, $69$~eV for MoSe$_2$, $68$~eV for WS$_2$, and $68$~eV for MoS$_2$. (b) Extracted band parameters of $\Delta E_{\mathrm{K}-\mathrm{\Gamma}}$ (red) and $\Delta E_{\mathrm{SOC}}$ (blue) for the different single layers. (c) Extracted hole effective masses of the valence band at the $\mathrm{\Gamma}$ (red) and K (blue) valleys.}
\label{Fig:3}
\end{center}
\end{figure*}

In all cases, the sample quality was inspected by sweeping the full photoemission energy spectrum at a photon energy of 145 eV, as shown for a subset of measured tungsten-based bilayer samples in Fig. \ref{Fig:2}(c). Besides the anticipated core levels for the TMDs, a peak is usually observed in the core level region corresponding to oxygen-bonded Si 2p \cite{schnyderUVirradiationInducedModification2003}. The peak is observed on TMD parts of the samples and its magnitude varies across different samples. For a small subset of samples, the removal of the encasing polymer stamp using chloroform fails, leaving the sample surface contaminated. The core-level spectrum of such a contaminated sample is shown in Fig. \ref{Fig:2}(c). Here, the TMD core level signal is strongly attenuated, the Si 2p signal is strong, and a broad feature is found around 5-10 eV, which can be attributed to an oxygen 2p signal \cite{coxElectronicStructureBi2xGdxRu207}. All this is congruent with a sample that is contaminated by a polymer film containing PDMS. Interestingly, the Si 2p signal remains even for successfully cleaned samples that display strong and sharp photoemission signals from both TMD core levels and valence bands, indicative of an otherwise uncontaminated surface. We therefore attribute the remaining Si 2p signal to residual PDMS from the gel-assisted exfoliation of the SL TMDs.

\section{Results and discussion}

\subsection{Valence band dispersion of single-layer TMDs}

We start by characterizing the valence band ARPES dispersion of SL WSe$_2$, MoSe$_2$, WS$_2$ and MoS$_2$ as shown in Fig \ref{Fig:3}(a). In all cases the SL TMD has been aligned with the $\mathrm{\Gamma}$-K direction of the hexagonal Brillouin zone (BZ) along the analyzer slit. In general, the SL TMD dispersion exibits a local maxima at $\mathrm{\Gamma}$. The $\mathrm{\Gamma}$-valley part of the band is characterized by a high photoemission intensity because it is mainly composed of out-of-plane transition metal $d_{z^2}$ and chalcogen $p_z$ orbitals that are well-matched to the linear polarization of our photon beam, enhancing the matrix elements of these features in our experimental geometry \cite{parasharPhotoemissionStudyTwisted2023}.

Towards K, the valence band splits into two bands due to spin-orbit coupling (SOC) with an energy separation $\Delta E_{\mathrm{SOC}}$. The intensity diminishes due to the orbital character switching to in-plane transition metal $d_{x^2 - y^2}$ and $d_{xy}$ orbitals [68]. The top-most spin-split branch at K constitutes the global VBM in all four cases.

The band offset of the VBM with respect to the Fermi level increases in the sequence WSe$_2$-MoSe$_2$-WS$_2$-MoS$_2$, which is expected from the ionization potentials of the materials \cite{schulmanContactEngineering2D2018}. However, due to the possible presence of spatially dependent local potential variations across the different samples, we focus on relative band alignments throughout our analysis, as they are independent of such variations.

The relative band alignment between K and $\mathrm{\Gamma}$, $\Delta E_{\mathrm{K}-\mathrm{\Gamma}}$, is extracted based on EDC fits and presented together with $\Delta E_{\mathrm{SOC}}$ in Fig. \ref{Fig:3}(b). It is observed that $\Delta E_{\mathrm{K}-\mathrm{\Gamma}}$  follows the same sequence as the band offset at K, indicating that switching the chalcogen from S to Se plays a dominating role for driving the band offsets. Spin-orbit splitting also influences the behavior as a high $\Delta E_{\mathrm{SOC}}$ pushes the valence band at K to higher energies, while not affecting the local maximum at $\mathrm{\Gamma}$. The observed $\Delta E_{\mathrm{SOC}}$ variation follows the expected trend with increased elemental mass. Additionally, WS$_2$ is the only material where  $\Delta E_{\mathrm{SOC}}>\Delta E_{K-\mathrm{\Gamma}}$. Thus, the bottom spin-split branch at K is below the valence band maximum at $\mathrm{\Gamma}$.  

Figure \ref{Fig:3}(c) summarizes extracted effective masses (in units of the free electron mass $m_e$) of the VBMs at K and $\mathrm{\Gamma}$, which are in agreement with previous reports \cite{Wilson:2017,Graham:2024b,Nguyen:2019}. Interestingly, MoSe$_2$ is a clear outlier with larger effective masses at both K and $\mathrm{\Gamma}$, signifying an enhanced band flattening effect caused by the Mo 4d and Se 4p bonding environment, which further increases the range of twist angles compared to the other TMDs where MoSe$_2$ homobilayers could form extended moiré bands.

\subsection{Twist-dependent band structure of WSe$_2$ homobilayers}

\begin{figure*}[t!]
\begin{center}
\includegraphics[scale=1]{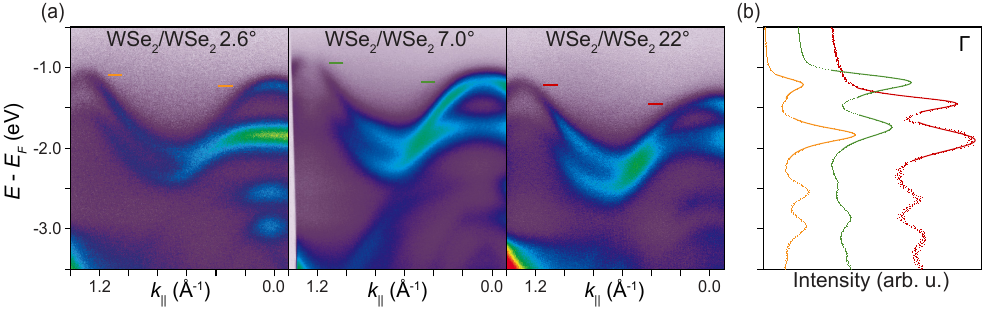}
\caption{(a) ARPES spectra for twisted WSe$_2$/WSe$_2$ homobilayers along the $\mathrm{\Gamma}$-K direction of the top layer. Ticks indicate the energies of the valence band at K and $\mathrm{\Gamma}$. Photon energies are $69$~eV for 2.6$^{\circ}$, $53$~eV for 7.0$^{\circ}$, and $60$~eV for 22$^{\circ}$. (b) EDCs at $\mathrm{\Gamma}$ with Lorentzian fits on linear backgrounds with colours corresponding to the ticks of the relevant spectra.}
\label{Fig:4}
\end{center}
\end{figure*}

ARPES spectra along $\mathrm{\Gamma}$-K for WSe$_2$ homobilayers with interlayer twist angles of 2.6$^{\circ}$, 7.0$^{\circ}$ and 22.0$^{\circ}$ are presented in Fig. \ref{Fig:4}(a). The most striking difference from the SL WSe$_2$ spectrum in Fig. \ref{Fig:3}(a) is the appearance of two bands around $\mathrm{\Gamma}$. This is caused by direct interlayer hybridization between the out-of-plane orbitals of states at $\mathrm{\Gamma}$ \cite{Yeh:2016}. Towards the K-valley, the bands follow the corresponding SL dispersion with the same $\Delta E_{\mathrm{SOC}}$ values as observed in isolated SL WSe$_2$.

By analyzing EDCs at $\mathrm{\Gamma}$, as shown in Fig. \ref{Fig:5}(b), we observe a variation of the $\mathrm{\Gamma}$-valley band splitting, $\Delta E_{\mathrm{\Gamma}}$, from $0.61\pm0.01$ eV to $0.45\pm0.01$ eV across the measured homobilayers. Furthermore, we find that the effective mass of the top band at $\mathrm{\Gamma}$ is reduced from $2.6\pm0.1$ $m_e$ for SL WSe$_2$ to $1.1\pm0.2$ $m_e$ for the homobilayer structures. The reduction in effective mass is caused by the $\mathrm{\Gamma}$-valley bands becoming more dispersive when they are split into bonding/anti-bonding pairs from the interlayer hybridization. 

The reduction in $\mathrm{\Gamma}$-valley splitting from the 2.6$^{\circ}$-twisted sample to the 22.0$^{\circ}$-twisted case is caused by an increasing vdW distance between the layers due to the twist angle dependent alignment of top and bottom Se atoms in the two adjacent WSe$_2$ layers, reducing the interlayer tunneling and thereby weakening the hybridization  \cite{Yeh:2016,Jones:2022,Vu:2025}. The interlayer separation is smallest at 0$^{\circ}$ and 60$^{\circ}$, as the layers can relax into 3R and 2H alignment, while it is largest at 30$^{\circ}$ \cite{Yeh:2016}. Thus, the magnitude of $\Delta E_{\mathrm{\Gamma}}$ directly measures interlayer interaction strength.

\subsection{Electronic Structure of TMD heterobilayers}

\begin{figure*}[t!]
\begin{center}
\includegraphics[scale=1]{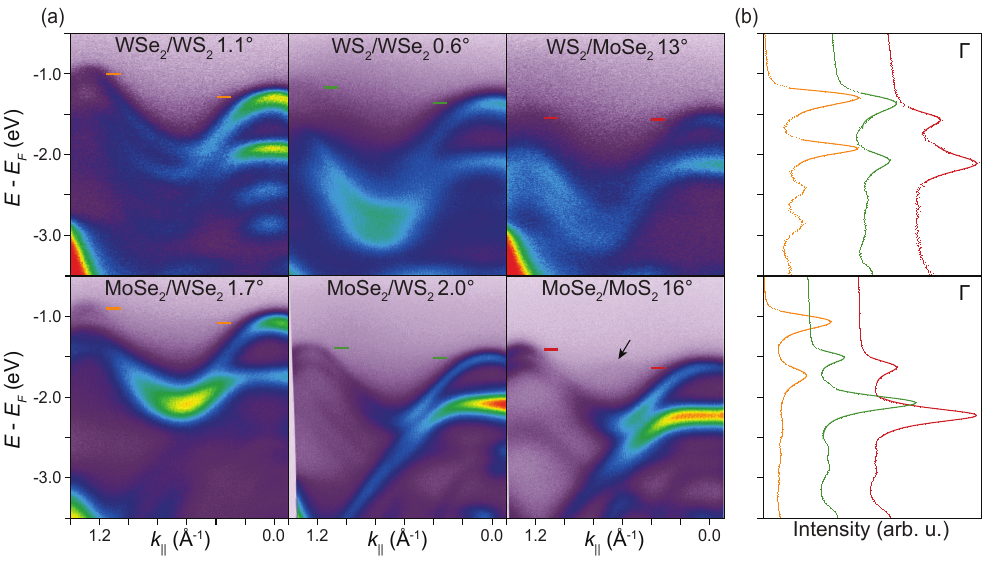}
\caption{(a) ARPES spectra for a variety of twisted heterobilayers along the $\mathrm{\Gamma}$-K direction of the layer that displays the global valence band maximum at K. Ticks indicate the energies of the valence band at K and $\mathrm{\Gamma}$. For MoSe$_2$/MoS$_2$ 16$^\circ$, the arrow marks a faint replica band feature. In reading order from top left, photon energies are $66$~eV, $60$~eV, $62$~eV, $57$~eV, $44$~eV, $69$~eV. (b) EDCs at $\mathrm{\Gamma}$ with Lorentzian fits on linear backgrounds with colours corresponding to the ticks of the relevant spectra..}
\label{Fig:5}
\end{center}
\end{figure*}

Measurements of the $E(k)$-dispersion for a representative selection of TMD heterobilayers with different stacking composition, order and interlayer twist angle are presented in Fig. \ref{Fig:5}(a). As in the WSe$_2$ homobilayer case, we observe two sets of bands around $\mathrm{\Gamma}$. EDC analysis of these bands, as shown in Fig. \ref{Fig:5}(b), reveals that both the band offsets and the splitting can not merely be explained by a superposition of the separate SL $\mathrm{\Gamma}$-valley bands observed in Fig. \ref{Fig:3}(a). They are modified by interlayer hybridization, similarly to the homobilayer case.

The K-valley bands of the top-most TMD that directly faces the synchrotron beam are clearly resolved, revealing an identical $\Delta E_{\mathrm{SOC}}$ as seen in the corresponding isolated SL compound, while the intensity of the lower TMD K-valley bands is greatly reduced. The disparate intensities at K are a result of weak coupling between top and bottom layer K-valley states and the surface sensitivity of the ARPES measurement. The inelastic mean free path is below 10 Å for the photoelectron kinetic energies measured here, which is equivalent to the depth of the bottom TMD layer \cite{leeAnomalousLatticeVibrations2010,terronesBilayersTransitionMetal2014,patraRoleStackingElectronic2024}. It is therefore expected that the top TMD layer will have a dominating contribution to the ARPES intensity, if the coupling to the bottom layer is weak. 

This surface sensitivity of ARPES causes alternation of TMD stacking order to invert the contrast of the K-valley bands stemming from the two layers, as seen via the spectra for the WSe$_2$/WS$_2$ and WS$_2$/WSe$_2$ heterostructures in Fig. \ref{Fig:5}(a). In both cases the $\mathrm{\Gamma}$-valley bands display similar relative intensities, as these represent strongly coupled interlayer states whereas the K-valley band intensities reflect the top layer. The change from strong hybridization at $\mathrm{\Gamma}$ to negligible hybridization at K is in line with the transition from out-of-plane to in-plane orbital character of the bands around these high symmetry points. Since the band offsets at K are very similar across the heterostructures and the isolated SL TMDs, the main changes to $\Delta E_{\mathrm{K}-\mathrm{\Gamma}}$ are driven by the hybridization at $\mathrm{\Gamma}$. However, across the studied bilayer samples, we do not observe any cases where the bands invert. Thus, the heterostructures retain the global VBM at K.

In the cases where the interlayer twist angle is below 2.0$^{\circ}$ (see WSe$_2$/WS$_2$, WS$_2$/WSe$_2$, MoSe$_2$/WSe$_2$ and MoSe$_2$/WS$_2$ ARPES data in Fig. \ref{Fig:5}(a)), one would expect moiré minibands to be closely spaced with moiré reciprocal lattice vectors of 0.1 Å$^{-1}$ or less \cite{yankowitzEmergenceSuperlatticeDirac2012}, and energy splittings of few tens of meV \cite{wangOriginMoirePotentials2026,rossiMoireReplicaBands2026,gatti2026moirevalencebandreplicas}. However, we find the intrinsic linewidth, $\delta E$, of the $\mathrm{\Gamma}$-valley band to vary between 0.16 and 0.33 eV as determined from fits of the EDCs in Fig. \ref{Fig:5}(b). Increased linewidth in similar samples has been argued to be a possible indicator of unresolvabe moiré minibands at $\mathrm{\Gamma}$, as these split the valence band into different closely spaced binding energies \cite{Stansbury:2021}. In general, we find that the linewidth appears relatively constant over the valence band spectrum, which is instead indicative of impurity scattering being the source of increased linewidth.

 \begin{figure*}[t!]
\begin{center}
\includegraphics[scale=1]{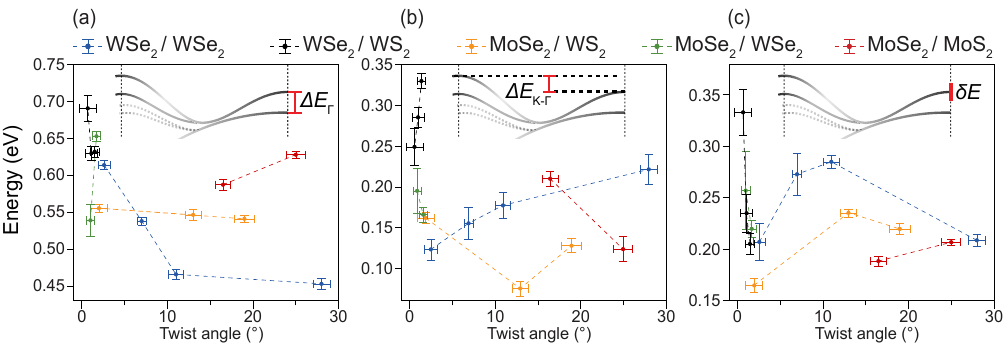}
\caption{Overview of extracted valence band parameters for all bilayer samples. Each parameter is indicated on the valence band schematic inside each diagram. (a) Energy splitting, $\Delta E_{\mathrm{\Gamma}}$, between the top two valence bands at $\mathrm{\Gamma}$. (b) Energy difference, $\Delta E_{\mathrm{K}-\mathrm{\Gamma}}$, between the valence band maximum at K, and the local valence band maximum at $\mathrm{\Gamma}$. (c) FWHM linewidth, $\delta E$, of the topmost valence band at $\mathrm{\Gamma}$.}
\label{Fig:6}
\end{center}
\end{figure*}

For a subset of bilayer samples with large twist angles and low incoherent background, we observe faint replica bands, as indicated in Fig. \ref{Fig:5}(a) for 16$^\circ$-twisted MoSe$_2$/MoS$_2$. These replicas are congruent with the main valence band states being shifted by a reciprocal lattice vector of the moiré lattice. However, we do not observe signs of hybridization gaps between replica and main bands, likely because such gaps are significantly smaller than the intrinsic linewidth of the measured dispersion. Such replica bands may also emerge from photoelectron diffraction effects in the photoemission process, which can only be unambiguously ruled out by observing hybridization effects \cite{Graham:2024b}. We refer to previous observations of such replicas where they are discussed in detail \cite{Jones:2022,fokdalObservationDodecagonalReplica2026}.

\subsection{Discussion of band parameters and linewidths}

Extracted values of $\mathrm{\Gamma}$-valley splitting, $\Delta E_{\mathrm{\Gamma}}$, the K-$\mathrm{\Gamma}$ band offset,  $\Delta E_{\mathrm{K}-\mathrm{\Gamma}}$, and the intrinsic linewidth at the local VBM at $\mathrm{\Gamma}$, $\delta E$, are summarized in Fig. \ref{Fig:6} for all measured TMD homo- and heterobilayer samples. 

While $\Delta E_{\mathrm{\Gamma}}$ decreases monotonically for WSe$_2$ homobilayers from 0$^{\circ}$ to  30$^{\circ}$ due to an increase in layer separation, a similar trend is not observed for the heterobilayers. In MoSe$_2$/WS$_2$ heterostructures the splitting and thus hybridization strength exhibits a weak dependence on twist angle. Interestingly, for MoSe$_2$/MoS$_2$ heterostructures the splitting increases with twist angle towards 30$^{\circ}$. We find that for the small-twist heterobilayers the values of $\Delta E_{\mathrm{\Gamma}}$ fluctuate substantially, which can be explained by the formation of complex atomic reconstructions which occur for homo- and heterobilayers at twist angles below 4$^\circ$ \cite{kinoshitaCrossoverRigidReconstructed2024,rodriguezComplexStrainScapes2023}. These reconstructions arise due to a complex interplay of in- and out-of-plane strain effects. They lead to formation of domains of low strain with sizes up to $\approx$100 nm, separated by domain walls with high strain accumulation \cite{rosenbergerTwistAngleDependentAtomic2020,vanwinkleRotationalDilationalReconstruction2023}. This may cause relaxations into large areas of 2H or 3R stacking configuration without a moiré potential present to drive further changes to the electronic structure \cite{Feraco:2024}. At low twist angles, these reconstructions are also sensitive to local twist angle variations on the submicron scale and heterogenous strain applied during stacking \cite{figueiredo2026,zhaoExcitonsMesoscopicallyReconstructed2023}. 

We also note that interlayer coupling strength can be influenced by impurities trapped between the layers. However, this would be expected to be correlated to an increase in linewidth from increased impurity scattering, which we do not observe when comparing Figs. \ref{Fig:6}(a) and \ref{Fig:6}(c).

In an idealized band structure engineering process, selection of material composition and twist angle would lead to smoothly tunable values of $\Delta E_{\mathrm{\Gamma}}$ and $\Delta E_{\mathrm{K}-\mathrm{\Gamma}}$. However, as seen in panels (a) and (b) in Fig.~\ref{Fig:6}, the applied fabrication procedure does not form a fully controllable experimental platform to obtain desired band alignments. While some material combinations generally produce higher $\Delta E_{\mathrm{K}-\mathrm{\Gamma}}$ values than others, (WSe$_2$/WS$_2$ over MoSe$_2$/WS$_2$), the obtained parameters vary substantially between samples. We attribute this to the uncontrolled source of PDMS contamination from the gel-assisted exfoliation, which can be present between the layers, as well as poor reproducibility of the heterogeneous strain applied during the stacking procedure. Such sample to sample variations could explain why $\Delta E_{\mathrm{\Gamma}}$ increases with twist angle for the MoSe$_2$/MoS$_2$ heterostructures.  Additionally, the presence of ripples, bubbles and folds are common defects in stacked samples based on exfoliated crystals \cite{diezmeridaHighyieldFabricationBubblefree2025}. Indeed, such defects were present in our heterostructures as determined from optical microscope images. While we can measure on a seemingly clean spot in the microARPES experiment, the defects can cause long-range mechanical strain on the scale of hundreds of nanometers. These areas would be laterally averaged within our 4 $\mu$m photon beam, causing a superposition of band contributions from many different, closely-spaced, structures. The overall effect of this would also be an apparent increase in the intrinsic sample linewidth \cite{vanwinkleRotationalDilationalReconstruction2023}.

We did not observe minigaps and flat bands due to moiré effects in either homo- or heterobilayer samples. In previous ARPES studies, minigap formation has only been observed around $\mathrm{\Gamma}$ in WSe$_2$ homobilayers with twist angles of 57.4$^{\circ}$ \cite{Gatti:2023} and 5.1$^{\circ}$ \cite{Ding:2022}. These samples were fabricated with traditional scotch-tape exfoliation without the possible contamination from a gel-assisted method to achieve higher yields. For \citet{Gatti:2023}, the so-called chip flip fabrication method was used, in which the SL TMDs are never in direct contact with solvents or polymer stamps. Crucially, both experiments were performed using zone plate focusing optics with spotsizes around 1 $\mu$m, which makes it possible to isolate areas with homogeneous, non-strained, stacking configurations. Intrinsic linewidths at $\mathrm{\Gamma}$ of $\delta E\approx0.1$ eV are thereby achieved, making the observation of moiré replica bands at low twist angles feasible.

These are singular samples in a growing literature of experiments, and several challenges remain for routinely observing TMD minibands in ARPES experiments. The expected gaps and bandwidths of minibands at small twist angles are on the order of 20 meV \cite{wangOriginMoirePotentials2026,rossiMoireReplicaBands2026,gatti2026moirevalencebandreplicas}, which places strict requirements on the experimental energy resolution as well as the sample quality and thereby achieved intrinsic linewidth $\delta E$. A manifold of flat bands with small bandwidths and minigaps easily resembles a single broad band if the linewidth parameters are suboptimal. 

New fabrication techniques such as the sliding disassembly of hBN after fabrication could lead to greatly improved sample purity as the TMD layers are protected by hBN during the entire fabrication process \cite{Pack:2026}. Polymer-free fabrication approaches based entirely in UHV are desirable but remain challenging to realize for precision twisted TMD bilayers \cite{Wang:2023,GrubisicCabo2023}, and are complicated to adopt for device integration to observe moiré conduction bands in gated samples.  Other promising approaches involve the recent demonstration of muscovite (mica) crystals as stamps \cite{babichPolymerfreeVanWaals2026}, or exfoliation of macroscopic crystals using gold tape, which produces large amounts of material and thus improves the probability of high-quality areas within each sample \cite{Liu:2020,Zaborski:2025,Olsen:2025}.

\section{Conclusion}

In conclusion, we have measured the $E(k)$-ARPES dispersion of SL TMDs with composition MX$_2$ where M$=\{$Mo,W$\}$ and X$=\{$Se,S$\}$, homobilayers of WSe$_2$ with interlayer twist angles between 2.6$^{\circ}$ and 22.0$^{\circ}$ and heterobilayers combining the SL TMDs with different stacking order and interlayer twist angles. We find significant variation in interlayer tunneling strength, as quantified by the bonding/anti-bonding splitting of the $\mathrm{\Gamma}$-valley bands. In the case of homobilayers, the splitting follows a clear trend of increasing layer separation with twist angle. For heterobilayers, the interlayer interaction and subsequent band alignment is mainly controlled by the material composition of the bilayer, whereas the twist angle dependency is overshadowed by sample variability from the applied fabrication method. Spatial inhomogeneity of atomic reconstructions on the submicron length scale together with intrinsic linewidths above 0.15 eV impede the observation of moiré band structures in ARPES spectral function measurements. Our measurements of TMD band parameters across several vdW layers establishes a benchmark for further studies pushing for reproducibly inducing moiré bands in TMDs.

\section{Data Availability}
The data used in this study is available on Zenodo \cite{Zenodo}.

\section{Acknowledgements}
The authors acknowledge discussions with Priya Mahadevan and Prasun Boyal. The work was funded/co-funded by the European Union (ERC grant EXCITE with project number 101124619). Views and opinions expressed are however those of the author(s) only and do not necessarily reflect those of the European Union or the European Research Council.  Neither the European Union nor the granting authority can be held responsible for them.  The authors acknowledge funding from the Novo Nordisk Foundation (Project Grant NNF22OC0079960) and from VILLUM FONDEN under the Villum Ascending Investigator Program (VIL83457).  C.S. acknowledges the Marie Sklodowska-Curie Postdoctoral Fellowship (proposal number 101059528). K.W. and T.T. acknowledge support from the CREST (JPMJCR24A5), JST and World Premier International Research Center Initiative (WPI), MEXT, Japan.\\

\end{document}